# Bistable Memory Effect in Noncoplanar Antiferromagnet $MnTe_2$

Michael Anthony Quintero[1], Yuta Ishii[2], Norisama Sasabe[2], Yuichi Yamasaki[2,3,4], Nhu-Quynh T. Phan[1], Kim-Khuong Huynh[1*], Bo Brummerstedt Iversen[1*]

[1]Center for Sustainable Energy Materials (CENSEMAT), Department of Chemistry, Aarhus University, Aarhus, Denmark.

[2]Center for Basic Research on Materials, National Institute for Materials Science (NIMS), Tsukuba, Japan.

[3]International Center for Synchrotron Radiation Innovation Smart, Tohoku University, Sendai, Japan.

[4]Center for Emergent Matter Science (CEMS), RIKEN, Wako, Japan.

[*]Corresponding authors. Email: hkkhuong@chem.au.dk, bo@chem.au.dk

## Abstract

Here, we report an intrinsic bistable memory effect in pristine single crystals of the noncoplanar antiferromagnet $MnTe_2$. A few tens of $Mn^{2+}$ moments per million align collectively across the macroscopic crystal, producing an uncompensated moment that emerges with antiferromagnetic order at 90 K with two stable orientations. A brief magnetic field applied and removed above the transition programs the orientation adopted on subsequent zero-field cooling. Quantitative magnetometry indicates that domain-wall spins carry this moment. We propose that short-range ferromagnetic correlations preserve the field history, with exchange bias selecting the orientation at the transition. We demonstrate that a single crystal of $MnTe_2$ is capable of storing/writing information readable by magnetometry. These findings serve as proof of principle for memory arising from intrinsic inhomogeneity in frustrated antiferromagnetic order.

Magnetic materials remain central to information storage. Their use as memory elements requires magnetic states that can be reproducibly programmed, retained, and read. Controlled structural disorder and microstructure have historically provided important means of tailoring magnetic hysteresis and reversal in recording media (*1*). Interfacial coupling offers an alternative and distinct means of controlling magnetic states: exchange bias couples ferromagnetic and antiferromagnetic regions, producing a preferred magnetization direction (*2*). This phenomenon has motivated extensive engineering of magnetic materials and heterostructures, yielding several technologies used in modern memory cells (*3*). In parallel, it is increasingly recognized that spatially distinct electronic and magnetic states can also emerge from competing interactions within a single crystallite. Electronic phase separation in colossal-magnetoresistive manganites and coupled charge and spin stripes in cuprates exemplify such self-organized inhomogeneity (*4, 5*). This raises the possibility that spontaneously formed magnetic interfaces could provide the coupling needed for memory within a structurally coherent material. Indeed, recent reports of exchange bias in $Fe_{\sim 1/3}NbS_2$ and $Co_3Sn_2S_2$ show that coexisting magnetic orders in single-phase materials can couple to produce exchange bias (*6, 7*). In both materials frustration produces spin-glass order which couple to distinct magnetic states, antiferromagnetic order and magnetic texture, respectively. An outstanding question is whether a magnetically frustrated material can produce exchange bias in the absence of the structural disorder required for spin glass formation. Here, we report a programmable magnetic memory effect in pristine single crystals of the frustrated noncoplanar antiferromagnet $MnTe_2$. The memory originates from intrinsic magnetic inhomogeneity between ferromagnetic-like domain-wall states and the surrounding antiferromagnetic domains, coupled through exchange bias within a continuous crystal lattice.

## Results

### $MnTe_2$ single crystal as a bistable memory element

Fig. 1A shows the pyrite structure of $MnTe_2$ with cubic space group $Pa\bar{3}1'$ ($1'$ represents the time-reversal symmetry) (*8*). The Mn lattice consists of edge-sharing Mn4 tetrahedra, an arrangement that inherently gives rise to geometric frustration (*9*). The compound exhibits a long-range antiferromagnetic (AFM) order at the Néel temperature $T_N \approx 90$ K, which is experimentally well-established with the spins of the $Mn^{2+}$ atoms arranged into 4 distinct magnetic sublattices as shown in Fig. 1B (*10-12*). The magnetization for each sublattice is oriented along one of the 3-fold axes of the FCC unit cell, resulting in a noncoplanar spin texture with zero net magnetization (*11*). The magnetic space group, $Pa\bar{3}$, differs from the nuclear space group only by loss of time reversal symmetry. High-quality $\mathrm{MnTe_2}$ single crystals obtained from self-flux synthesis were used in this study (Fig. 1C); their quality is confirmed by a combination of synchrotron single crystal X-ray diffraction and chemical composition analyses (Fig. 2).

The magnetization of a crystal going through a transition from paramagnetic state at $T > T_{\mathrm{N}}$ to a long-range AFM order at $T < T_{\mathrm{N}}$ usually decreases (*13, 14*). However, we discover that clean $\mathrm{MnTe_2}$ crystals intrinsically host a ferromagnetic (FM)-like uncompensated moment in its AFM state. The zero-field orientation of this uncompensated moment, which is denoted by $\delta m$, is switchable between the $[001]$ and $[00\bar{1}]$ directions. The FM-like behavior is evident in the sharp upturns displayed by the magnetization of the crystals Field-Cooled (FC) across $T_{\mathrm{N}}$ (Figs. 1E, G, and I). The low temperature FC magnetization exceeds the value right above the $T_{\mathrm{N}}$ by $\delta m \approx 20 \times 10^{-6} \mu_{\mathrm{B}}$ per $\mathrm{Mn^{2+}}$ ion, where $\delta m = \delta \mathrm{Mn}_{\mathrm{DW}}^{2+} \times \mu_{\mathrm{Mn}^{2+}}$, $\delta \mathrm{Mn}_{\mathrm{DW}}^{2+}$ is the fraction of $\mathrm{Mn^{2+}}$ sites whose moments do not comply with the AFM order, and $\mu_{\mathrm{Mn}^{2+}}$ is the moment of an $\mathrm{Mn^{2+}}$ ion. Using $\mu_{\mathrm{Mn}^{2+}} = g\mu_{\mathrm{B}}\sqrt{S(S+1)}$, with $g \approx 2$, $\mu_{\mathrm{B}}$ the Bohr magneton, and $S = 5/2$, we estimate that $\delta \mathrm{Mn}_{\mathrm{DW}}^{2+}$ is of the order of part-per-million (ppm).

The reading magnetic field $\mathbf{H}_{\mathrm{r}}$ used in Figs. 1E, G, and I is a small field, $H_{\mathrm{r}} = 50$ Oe, applied along the $[001]$ axis of the crystal (see also Figure S3). The positive $\delta m$ indicates that the moments of $\delta \mathrm{Mn}_{\mathrm{DW}}^{2+}$ are collectively parallel to $\mathbf{H}_{\mathrm{r}}$. The parallel alignment of the uncompensated spins always appears in low-field FC measurements, and its observations are reproducible in several clean $\mathrm{MnTe_2}$ crystals, although its magnitude show a dependence on sample (Figures S4-S6). The observed behaviors are distinct from spin-glass related phenomena (*7*). We will show that the sign of $\delta m$ after the crystal is zero-field-cooled (zfc) is switchable, corresponding to the orientation of the moments of $\delta \mathrm{Mn}_{\mathrm{DW}}^{2+}$ being bistable between the $[00\bar{1}]$ and $[001]$, even when the direction of $\mathbf{H}_{\mathrm{r}}$ is fixed.

Fig. 1D describes the read/write procedure for a $\mathrm{MnTe_2}$ single crystal memory in the temperature-magnetic field ($T$-$H$) plane. In the initial zero-field-cooled Field-Warming (zfc-FW) experiment, the crystal is cooled from room temperature (*RT*) to a low temperature (*LT*), e.g. 5 K, at zero-field, after that a small magnetic field $H_{\mathrm{r}}$ is then applied (red dotted line). The magnetization $M$ of the crystal is then measured while being warmed up (zfc-FW) and cooled down (FC) along the red and blue dashed line $B \rightarrow D \rightarrow B$, respectively. Fig. 1E shows that $\delta m$ remains positive in both zfc-FW and FC branches in these initial measurements.

To flip the sign of $\delta m$ in the zfc-FW branch, the sample is warmed to $T_{\mathrm{W}} = 200\ \mathrm{K} > T_{\mathrm{N}}$ under zero-field, a writing field $H_{\mathrm{w}} = 1\ \mathrm{T}$ is applied and removed (orange $T_{\mathrm{w}}C$ line), and the sample is cooled to *LT* under zero-field (dashed red line), $B \rightarrow LT \rightarrow T_w \rightarrow C \rightarrow T_w \rightarrow LT$. The crystal is eventually brought to point *B* with the application of the small $H_{\mathrm{r}}$ field (Fig. 1D). The magnetization curve during the application of $H_{\mathrm{w}}$ is linear (Fig. 1F). As shown in Fig. 1G, the writing process brings $\delta m$ to $\sim -20 \times 10^{-6}\ \mu_{\mathrm{B}}/\mathrm{Mn}^{2+}$ at LT (the low temperature value of the zfc-FW branch). In warming up (zfc-FW measurement, red *BA* line), $\delta m$ diminishes to zero as the crystal exits the AFM order at $T > T_{\mathrm{N}}$ (Fig. 1G). In subsequent FC (sample tracing the blue *AB* line, Fig. 1D), $\delta m$ flips back to $\sim +20 \times 10^{-6}\ \mu_{\mathrm{B}}/\mathrm{Mn}^{2+}$. Fig. 1G also shows that the bifurcation between the zfc-FW and FC branches occurring at $T_{\mathrm{N}}$ is nearly symmetrical.

To reverse to the original state in Fig. 1E, the described writing process is repeated at $T_{\mathrm{w}} = 200\ \mathrm{K}$ but with the write-field pointing in the opposite direction, i.e., $H_{\mathrm{w}} = -1\ \mathrm{T}$ ($T_{\mathrm{w}}C'$ line in Fig. 1D, magnetization curve in Fig. 1H), $LT \rightarrow T_w \rightarrow C' \rightarrow T_w \rightarrow LT$. The measurement carried out in $H_{\mathrm{r}}$ shows that $\delta m$ reverts to $\sim 20 \times 10^{-6}\ \mu_{\mathrm{B}}/\mathrm{Mn}^{2+}$ at the starting of the zfc-FW branch, whereas the FC curve remains virtually unchanged (Fig. 1I).

The orientation of $\delta m$ after zfc is thus programmable, whereas its magnitude is stable at $|\delta m| \approx 20 \times 10^{-6}\ \mu_{\mathrm{B}}/\mathrm{Mn}^{2+}$ between switching. Therefore, every clean $\mathrm{MnTe}_2$ crystal can function as a bistable memory element. Here, we summarize a few important details that can shed light into the physical mechanism governing this rather unusual memory effect. When $\delta m$ is positive, it indicates a parallel alignment of the uncompensated spins to the read-field, $\delta \mathrm{Mn}^{2+}_{\mathrm{DW-spins}} \parallel \mathbf{H}_{\mathrm{r}}$, whereas, when $\delta m$ is negative, the spins are collectively antiparallel to the read-field, $\delta \mathrm{Mn}^{2+}_{\mathrm{DW-spins}} \parallel -\mathbf{H}_{\mathrm{r}}$**.** Positive ($\delta m > 0$) and negative ($\delta m < 0$) values thus correspond to alignment along the $[001]$ and $[00\bar{1}]$, respectively. In either orientation, $\delta m$ clearly develops with the long-range AFM order and is negligible at $T > T_{\mathrm{N}}$. Interestingly, the sign of the zfc-$\delta m$ can be selected by a brief application of a strong write-field $H_{\mathrm{w}}$ *at temperatures far above* $T_{\mathrm{N}}$. The crystal

thus can remember the spin polarization induced by $H_{\mathrm{w}}$ in the absence of the long-range AFM order. In entering the AFM phase, this spin polarization quickly grows into the detectable $\delta m$. Moreover, the resulting sign of $\delta m$ and the direction $H_{\mathrm{w}}$ are opposite. A write-field parallel to $[001]$ induces a $\delta m$ with $[00\bar{1}]$-orientation, being negative with respect to the positive $H_{\mathrm{r}}$, and vice-versa. Additional measurements carried out with $\mathbf{H}_{\mathrm{r}} \parallel [00\bar{1}]$ verifies this sign selection-rule (Figure S4). Finally, the described read-write procedure only affects the zfc-$\delta m$, whereas the FM-like FC branch remains unchanged and can be used as the reference state.

## Crystal quality

We performed extensive structural, chemical, spectroscopic, and transport characterization to establish the quality of the flux-grown crystals and evaluate possible extrinsic origins of the observed magnetic behavior. Synchrotron single-crystal X-ray diffraction (SCXRD) data were collected with $(\sin\theta/\lambda)_{\mathrm{max}} = 0.705\ \mathrm{\AA}^{-1}$ and more than $13000$ reflections (160 unique). Precession images show sharp reflections without detectable structural diffuse scattering (Fig. 2A, also Figure S1). All observed reflections belong to a single crystallographic domain, with no additional reflections attributable to secondary crystalline phases or structural domains, resulting in a merging $R$-factor of $R_{\mathrm{int}} \approx 5.3\,\%$. Structure solution from SCXRD data confirmed that our $\mathrm{MnTe_2}$ samples crystallized in the reported pyrite structure. Refinement of the SCXRD data converges to a very low residual factor of $R_1 \approx 0.4\,\%$ at full occupancy of both Mn and Te (Table S1). The featureless residual electron density maps indicate the absence of interstitials atoms and structural disorder (Figs. 2B,C). No structural transition is detectable, and the dimensions of the unit cell shrink barely by $0.4\,\%$ upon cooling from $100$ K to $40$ K (Table S1).

Complementary SEM-EDX mapping (Fig. 2D) shows homogeneous Mn and Te distributions with an average composition of $\mathrm{MnTe_{2.0}}$. X-ray absorption spectroscopy (Fig. 2E) is consistent with a high-spin $d^5$ configuration and $\mathrm{Mn^{2+}}$, while electrical resistivity exhibits a residual-resistivity ratio of $\rho(400\ \mathrm{K})/\rho(5\ \mathrm{K}) \approx 7.86 \times 10^4$ (Figure S2). These measurements establish the exceptional structural and chemical quality of the crystals and strongly constrain explanations based on compositional inhomogeneity, crystallographic disorder, secondary phases, or a bulk structural transition. The origin of $\delta m$ must therefore be hidden within the intrinsic magnetism of $\mathrm{MnTe_2}$.

## Magnetic phase diagram

The first measurement (Fig. 3A, $100$ Oe) is carried out with the $\delta m < 0$ state (similar to Fig. 1G). With increasing applied field, the initially large bifurcation between the zfc-FW and FC magnetic susceptibilities ($\chi$’s) shrinks quickly. The FC-branch exhibits a drastic transformation from being FM-like to a conventional AFM behavior, and the zfc-FW branch also clearly shifts upwards. At high fields, the uncompensated moments $\delta m$ reduces to virtually zero and the memory function is thus absent. Additionally, the approximate plateau located around $60$ K is consistent with similar anomalies observed in thermal transport and Mössbauer spectroscopy (*15, 16*). The kink at $T_{\text{cant}} \approx 14$ K suggests the occurrence a spin canting. See Figure S7 for the complete data including both directions of $\mathbf{H}$.

At temperatures as high as $200$ K, where the long-range AFM is completely absent, the inverse susceptibility $\chi^{-1}$ begins to deviate from the linear Curie–Weiss law (Fig. 3B). The deviation enhances significantly with cooling down until the occurrence of the AFM transition at $T_{\text{N}}$. This observation agrees well with earlier neutron studies, which show a strong magnetic diffuse scattering persisting around the $[100]$ (equivalent to $[001]$) magnetic Bragg reflection from well-above to much lower than $T_{\text{N}}$ (*10, 11*). The diffuse scattering is attributed to a short-range magnetic correlation (SRMC) of $Mn^{2+}$ spins along the $[100]$, or equivalently, $[001]$ direction (*10, 11*). In a good agreement, at both sides of $T_{\text{N}}$, clear X-ray magnetic circular dichroism (XMCD) signals are detected by $[001]$-directed X-ray beam with photon energy tuned to Mn-$L_{2,3}$ edge, indicating the persistence of a $Mn^{2+}$-magnetization along $[001]$ (Figure S8).

The combination of the presented magnetometry and XMCD, in conjunction with earlier neutron observations suggests that the SRMC at $T > T_{\text{N}}$ develops into the uncompensated moment $\delta m$ coexisting with the AFM order in cooling through $T_{\text{N}}$; the $Pa\bar{3}$ symmetry of the later does not allow any XMCD effect. Notably, the SRMC-associated magnetization is barely detectable at $T > T_{\text{N}}$, however it abruptly transforms into the macroscopically observable $\delta m$ that grows quickly alongside the long-range AFM order in crossing $T_{\text{N}}$. The development of the magnitude of uncompensated moment $\delta m$ with decreasing temperature (Fig. 1E, G, I) corresponds to an increase in the volume fraction $\delta \text{Mn}_{\text{DW}}^{2+}$ hosting them, which appear to occur hand-in-hand with that of the long-range AFM.

The interaction between the filamentary ($\sim$ ppm) FM-like clusters of $\delta\mathrm{Mn}_{\mathrm{DW}}^{2+}$ with the long-range AFM order is revealed by field-dependent magnetization curves $M(H)$. Although the curves are nearly linear over the full temperature range from $4$ K to $400$ K (Figure S9), close examination of the low-field region reveals a small hysteresis loop with a finite coercive field and remanent magnetization which are nearly constant with temperature, approximately $30$ Oe and $3.9 \times 10^{-5}\ \mu_{\mathrm{B}}/\mathrm{Mn}^{2+}$, respectively (Fig. 3C). These magnitudes are of the same order as $\delta m$, however they barely exceed the detection limit of our magnetometer. More important is the horizontal shift $H_{\mathrm{EB}} \approx 90$ Oe shown by the loops below $T_{\mathrm{N}}$ (Fig. 3C, also Figure S9). Such displacement of $M(H)$ hysteresis is a signature of exchange bias commonly found at AFM-FM hetero-interfaces (*2, 13, 14*). As shown in Fig. 3D, the temperature dependence of $H_{\mathrm{EB}}$ signals the abrupt intergrowth of an interface between the AFM and the FM-like $\delta\mathrm{Mn}_{\mathrm{DW}}^{2+}$-clusters that intrinsically emerges at $T_{\mathrm{N}}$.These observations are summarized by the magnetic phase diagram in Fig. 3E.

In region I above $T_{\mathrm{N}}$, the long-range AFM order is absent, and the magnetism is governed by the FM-like SRMC. The shading in this region is proportional to the deviation between $\chi^{-1}$ and $\chi_{\mathrm{Curie}}^{-1}$. The writing action described in Figs. 1D, F, H is effective in the high field limit of this region. Below $T_{\mathrm{N}}$, the AFM response separates into two field-dependent regimes which are clearly seen via color mapping the difference $\chi_{\mathrm{FC}} - \chi_{\mathrm{zfc\text{-}FW}}$. Region II at low fields is characterized by the large bifurcation and is the active area of the memory function of $\mathrm{MnTe}_2$. The kink at $T_{\mathrm{cant}}$, which probably is due to a spin-canting transition, divide the sub-regions IIa and IIb. At higher fields (region III), the memory function is suppressed and the response approaches that of a conventional AFM.

## Discussion

Figs. 1G, H, I show that the uncompensated moment $\delta m$, which is key to the memory effect, not only coexists but intergrows with the long-range AFM upon cooling through $T_{\mathrm{N}}$. The volume fraction hosting $\delta m$, being filamentary at the order of tens of ppm, is limited in the low field region II (Figs. 3A, D), in which the long-range order AFM naturally fragments into smaller domains (*17, 18*). In the larger fields of region III, the spin-canting induced by Zeeman coupling favors

configurations with fewer domain states, and $\delta m$ vanishes. These observations lead to the attribution of $\delta m$ to the ferromagnetic alignment of the $Mn^{2+}$ moments at the walls separating AFM domains, with $\delta \mathrm{Mn}_{\mathrm{DW}}^{2+}$ being the total volume fraction of these domain walls (DWs). A spatially segregated spin texture consisting of thin FM-like walls separating domains of non-coplanar AFM order thus govern the magnetic memory effects in region II. Multiple AFM/FM interfaces between the FM-like DWs and the AFM domains emphasize EB coupling, and a $MnTe_2$ single crystal is thus magnetically similar to the well-known multilayer AFM/FM nanostructures, in which EB coupling underlies various domain-related memory effects (*2, 19-22*). Interestingly, here the magnetic inhomogeneity intrinsically develops with cooling from *RT*, resulting in the growth of ideal magnetic interfaces within a single-phase, ultra clean single crystal.

The writing mechanism (Figs. 1D-I) draws a direct connection between the SRMC clusters above and the DWs below $T_{\mathrm{N}}$. With respect to the current 3D frustrated AFM order (*9*), the SRMC-clusters hosting $[001]$-oriented moments closely relates to the soliton-DWs in planar triangular lattice proposed earlier (*23*). In cooling through $T_{\mathrm{N}}$, these preexisting, magnetically pinned regions can play the role of centers of nucleation for DW states, which are energetically favorable and thus intergrow with the AFM order. The applied $H_{\mathrm{r}}$-field used in FC experiments, although small, is capable of co-aligning these regions along $[001]$ through the $T_{\mathrm{N}}$ transition, resulting in the FM-like upturn in the FC curves. The brief application and removal of the strong field $H_{\mathrm{w}}$ at $T_{\mathrm{w}}$ leaves the SRMC in a remnant state polarized along $[001]$. In zero-field cooling through $T_{\mathrm{N}}$, the Zeeman energy from the applying field is absent, and EB exchange decides the direction of DW-moments. Our experiments show that EB coupling always flips the orientation of DW-moments (Fig. 1H, I). Such reversal of the FM-moments is known in AFM/FM multilayer structures (*19, 20, 24*). However, the microscopic reversal mechanism is still unclear. The frustrated magnetism in $MnTe_2$ from which the presented memory effect stems from remains rather uninvestigated. Future knowledge on the frustrated AFM order and its preferable microscopic domain structure are necessary to improve the understanding of this single-crystal memory element. The effects reported here are not realized by earlier works showing reminiscent FC/zfc-FW properties in isostructural $NiS_2$ and $MnTe_2$ itself (*12, 25*). The memory effect exhibited by $MnTe_2$ is instead similar to those engineered in artificial multilayer magnetic structures. The existence of frustration-driven crystalline magnetic memory motivates further exploration of how the functional properties of frustrated magnets might address technological challenges.

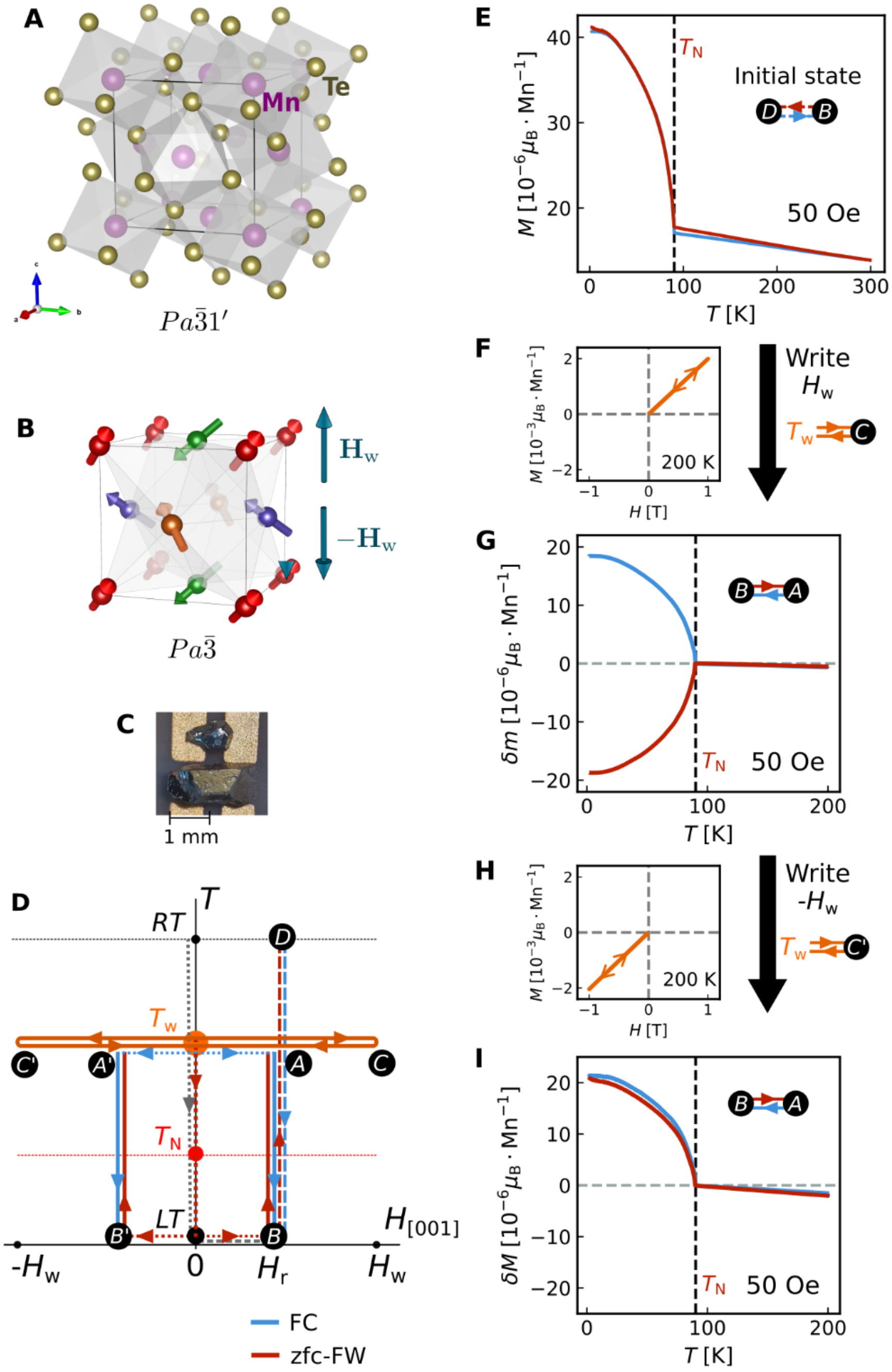

***Fig. 1. $MnTe_2$ single crystal functions as a free-standing memory element.*** *(**A**) Cubic pyrite structure of $MnTe_2$ (space group $Pa\bar{3}1'$) and (**B**) its noncoplanar AFM structure below $T_N \approx 90$ K with magnetic space group $Pa\bar{3}$. (**C**) $MnTe_2$ single crystals obtained from flux synthesis. Each $MnTe_2$ crystal can function as a bistable memory element following the read/write mechanism*

*shown in (**D**). The zfc-FW memory states and their FC references are shown in (**E, G, H**). The magnetization curves of the writing process are shown in (**F, H**). See text for more details.*

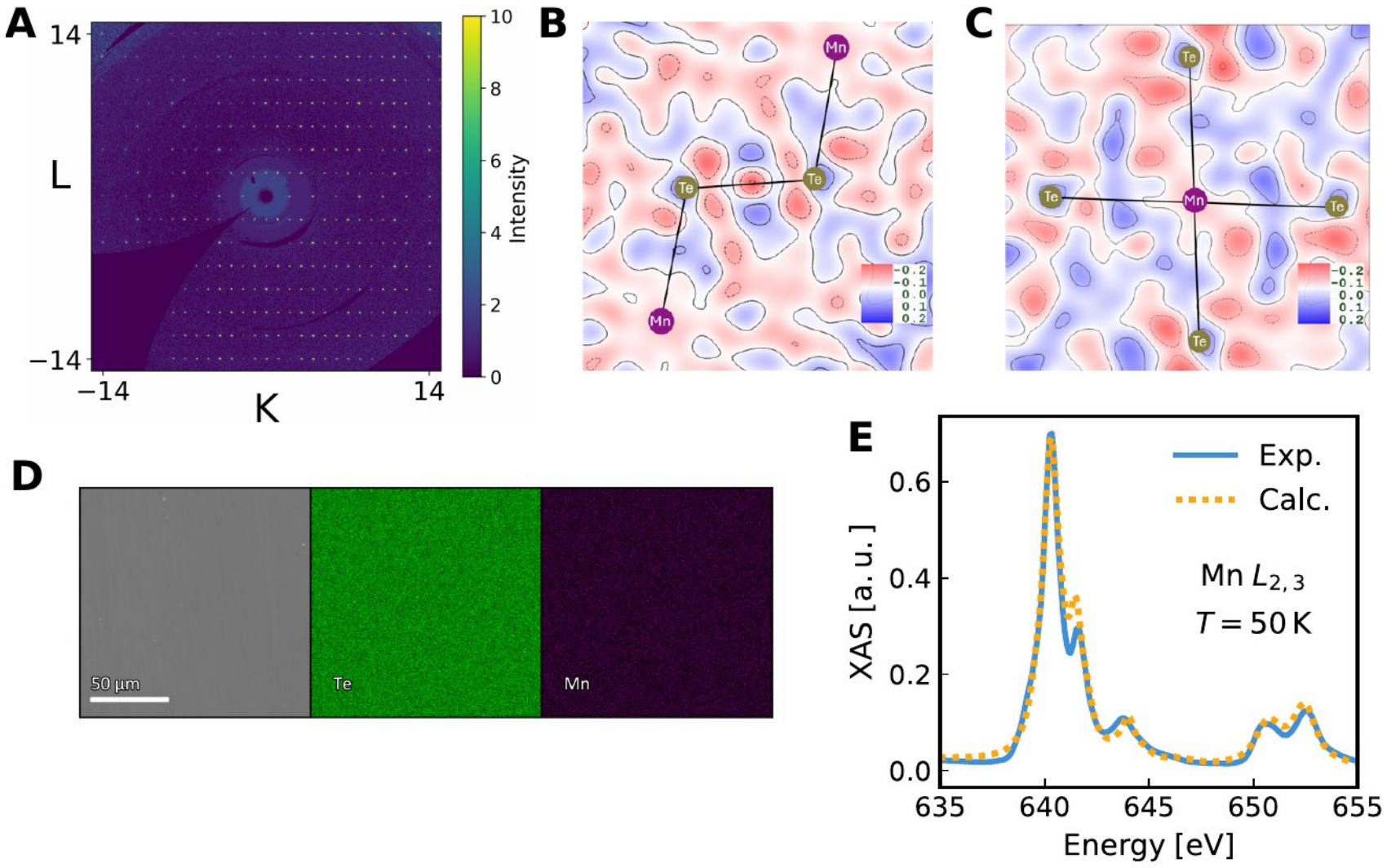

***Fig. 2. High-quality $MnTe_2$ single crystals.*** *(**A**) SCXRD image of the (0kl) plane. (**B, C**) Residual electron density cross sections through Mn octahedra and Te-Te dimers. The contour level is given in electrons per $Å^3$. (**F**) Scanning electron microscope image and energy-dispersive X-ray spectroscopy elemental mapping of polished a MnTe2 single crystal. (**E**) X-ray absorption spectrum collected at $50$ K.*

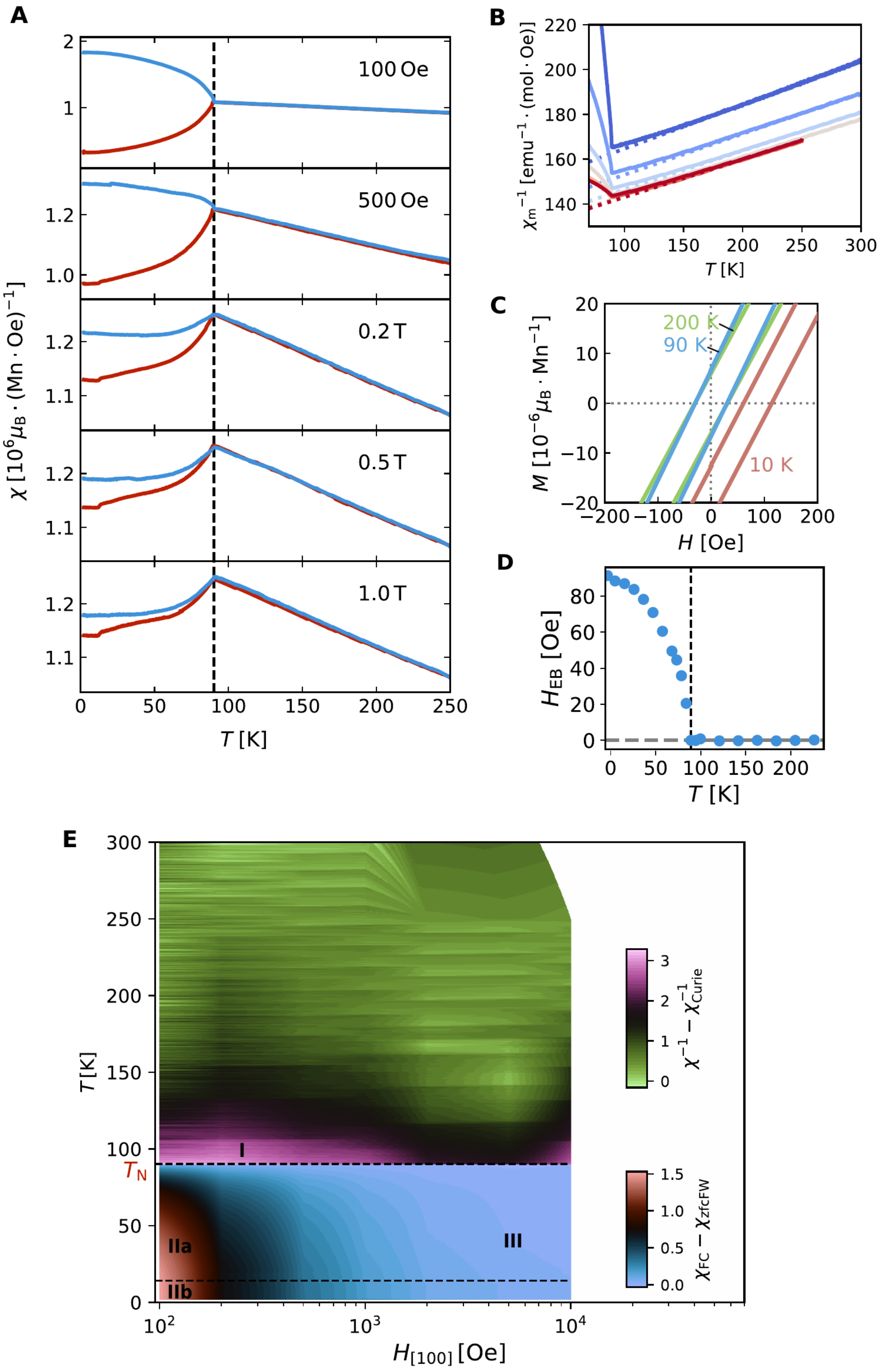

***Fig. 3. Magnetic phase diagram.*** *(**A**) Temperature-dependent magnetic susceptibility ($\chi$) measured under different strength of $[001]$-oriented magnetic field. (**B**) Inverse susceptibilities showing clear deviation from the Curie-Weiss linear law (dashed lines). (**C**) Hysteresis in the*

*magnetic-field dependence of magnetization, $M(H)$, at selected temperatures. The curve measured at $10$ K shifts clearly to $H_{EB} \approx 90$ Oe. (**D**) Temperature dependence of $H_{EB}$ extracted from $M(H)$ curves, showing an abrupt increase at $T_N$. (**E**) Magnetic phase diagram of $MnTe_2$.*

## Acknowledgments

The authors are grateful to Kasper R. Borup and instrumentation support. J. Lustikova, M. Kimata, and T. Nakamura are thanked for discussion.

## Funding

The work was supported by the Villum Foundation (25861), the Danish National Research Foundation (DNRF189), the Carlsberg Foundation (CF24-1527), and the Independent Research Fund Denmark (Danscatt). The synchrotron experiments were performed at SPring-8 BL02B1 with the approval of the Japan Synchrotron Radiation Research Institute (JASRI) (proposal Nos. 2018b0078, 2019a0159 and 2021a1744). Synchrotron XAS measurements were performed at Photon Factory BL-16A with approval of Photon Factory Program Advisory Committee (Proposals No. 23G664 and 24G630).

## Author contributions:

K.-K.H. conceptualized the framework. M.A.Q., K.-K.H., and B.B.I. coordinated the study. M.A.Q. and K.-K.H. prepared the original manuscript draft. B.B.I. supervised the project and secured funding. M.A.Q. grew single crystals of $MnTe_2$ and carried out scattering experiments and analysis. K.-K.H. carried out the measurements of magnetic and transport properties, analyzed the data. K.-K.H. and M.A.Q. interpreted the results. N.-Q.P. conducted electron microscopy and elemental analysis. Y.I. and Y.Y. collected and analyzed XMCD spectra. Y.Y. and N.S. performed the theoretical calculations of XAS spectra. All authors performed formal analyses, verified, edited, and reviewed the manuscript.

## Competing interests

There are no competing interests to declare.

## Data, code and materials availability

The structure solutions for $MnTe_2$ obtained from SCXRD refinement are deposited in the form of a crystallographic information files (CIF) in the Cambridge Structural Database. Deposition numbers 2552697-2552700.

## Supplementary materials

Materials and Methods

Supplementary Text

Figs. S1 to S

Tables S1

References *(32-32)*

# Supplementary Materials for

# Bistable Memory Effect of Noncoplanar Antiferromagnet $MnTe_2$

Michael Anthony Quintero, Yuta Ishii, Norisama Sasabe, Yuichi Yamasaki, Nhu-Quynh T. Phan, Kim-Khuong Huynh[*], Bo Brummerstedt Iversen[*]

[*]Corresponding authors. Emails: hkkhuong@chem.au.dk, bo@chem.au.dk

**This PDF file includes:**

Materials and Methods

Supplementary Text

Figures S1 to S9

Tables S1

# Materials and Methods

## Crystal Growth

All elements were used as obtained: Mn-325 mesh powder (99.9 %, Chempur) and Te pieces (99.999 %, low oxygen, Chempur). The starting materials were stored in an Ar glovebox with $< 0.1$ ppm $H_2O$ and $< 0.1$ ppm $O_2$. Single crystals of $MnTe_2$ were prepared as follows: 0.1944 g (3.545 mmol) of Mn powder and 1.8056 g (14.150 mmol) of Te pieces were massed in the Ar glovebox and ground together in an agate mortar and pestle until homogeneous. The ground powder was loaded into an unused Canfield-style graphite crucible and loaded into a 12 mm ID 15 mm OD fused silica tube cushioned above and below with silica wool. The tube opening was wrapped in parafilm, removed from the glovebox, necked down, evacuated to 2x10-4 mbar, and flame sealed. The sealed tube was wrapped in Kaolwool and inserted into a 26 mm ID 30 mm OD fused silica tube and placed upright in a Nabertherm box furnace. The tube was heated to 740° C at 100°C/h and soaked for 12 hours, slow cooled to 470°C at 3°C/h. At 470°C, the tube was removed from the furnace, inverted, and centrifuged at 1500 RPM for 1 minute. It was then removed and allowed to cool to RT before opening.

## Single Crystal X-ray Diffraction

A $70 \times 50 \times 30\ \mu m^3$ single crystal was picked from the flux filtrate and glued to a class fiber for measurement. Data were collected at the BL02B1 beamline of the SPring-8 synchrotron in Japan with an X-ray energy of 50 keV (0.247267 Å) for temperatures 40 K, 60 K, and 70 K, and at X-ray energy of 0.246339 Å at 100 K using a Huber four-circle (quarter $\chi$) goniometer equipped with a Pilatus3 X 1MCdTe (P3) detector. The images were converted to the Bruker “.sfrm” format (*26*) and integrated using SAINT-Plus (*27*). The integrated data were processed and corrected using SADABS (*28*). The structure was solved using ShelXT and refined with an independent atom model (IAM) in ShelXL (*29*) using the Olex2 GUI (*30*).

## SEM-EDX

The surface morphology and element composition of the $MnTe_2$ single crystal is analyzed by field-emission scanning electron microscope energy-dispersive X-ray spectroscopy (SEM-EDS). The single crystal was polished and cleaned with acetone and ethanol before performing SEM-EDS. SEM images were recorded on a TESCAN CLARA SEM equipped with an E-T detector using 15 keV and 300 pA. EDS measurements were performed under 15 keV and 3 nA.

## X-ray Absorption Spectroscopy (XAS) and X-ray Circular Dichroism (XMCD)

XAS and XMCD measurements around Mn $L_{2,3}$ edges were performed at BL-16A of Photon Factory, KEK, Japan. The spectra were acquired using the total electron yield (TEY) method. For XMCD measurements, the helicity of the circularly polarized X-rays was switched between left and right polarization at a frequency of 10 Hz to enhance measurement sensitivity and suppress systematic drifts. An external magnetic field was applied parallel to the X-ray incident direction. The spectra were calculated using the EDRIXS code (*31*). The crystal-field parameters were determined from the actual crystal structure (mp-21893, primitive cell) (*32, 33*). The spectra were obtained by exact diagonalization of the full multiplet Hamiltonian for the $2p^6 3d^5$ ground and $2p^5 3d^6$ excited states, incorporating intra-atomic Coulomb interactions, spin-orbit coupling, and the crystal-field effects.

## Magnetic Susceptibility

Single crystals with mass varying from 2 mg to 8 mg were selected for magnetic measurement. The weight of the sample was measured by an analytic balance with the accuracy of 0.1 mg. The crystal was mounted to a quartz paddle with a tiny drop of G-varnish before inserting into the sample chamber of QD-MPMS 3 magnetometer (Figure S3). Attention was paid during the sample handling to avoid contamination from extrinsic magnetic impurities. The magnetic moment of the sample was measured as a function of temperature and magnetic fields by the built-in Vibrating Sample Magnetometry module of the MPMS. The exchange bias $H_{\mathrm{EB}}$ is estimated as the center of the hysteresis loops.

## Resistivity

A single crystal cleaved into a rectangular slab of approximately $0.8 \times 0.53 \times 0.12 \times$ $mm^3$ for resistivity measurement. The cleavage is generally parallel to the $(100)$ family of crystallographic planes. Four $\phi$-25 $\mu$m gold wires were attached to the sample using DuPont silver paste. The sample was mounted on a rotating platform for a QD-PPMS rotator. Resistivity was measured in the standard four-point-probe technique with using either a DC-resistivity or an Electric Transport Options of the PPMS.

# Supplementary Text

## Synthetic details for $MnTe_2$ growth

Metal tellurides are often grown by physical vapor transport, direct solidification, or flux methods. Upon inspection of the Mn-Te phase diagram (*34*), $MnTe_2$ melts incongruently into MnTe and Te. Therefore, cooling a stoichiometric $MnTe_2$ melt produces a mixture of MnTe, $MnTe_2$, and Te rather than a large $MnTe_2$ single crystal. This prevents the growth of large crystals by direct solidification. Separating crystallites from the mixture is possible, but handling can impart strain, alter the crystallinity of the target phase, and influence its measured physical properties. There is also a risk of MnTe intergrowth: because MnTe nucleates first, $MnTe_2$ may grow from existing MnTe crystals.

To mitigate these problems, we separated the grown crystals from the molten flux at high temperature by centrifugation, using a custom Canfield-style graphite crucible set. We chose a 1:4 Mn:Te ratio to selectively crystallize $MnTe_2$ upon cooling along the liquidus curve leading to $MnTe_2$. Centrifugation at $470^\circ C$ allowed the remaining molten Te-rich solvent to separate from the crystals.

This approach allowed us to harvest crystals without risking mechanical deformation. The graphite Canfield crucibles enable facile separation of solids from liquids at elevated temperatures while protecting fused silica from reactive melts. At high temperatures, graphite also reacts with oxygen to form $CO_2$, creating an in-situ oxygen-free environment. This is advantageous because even small oxide concentrations can produce binary metal oxides whose properties may mask or interfere with the intrinsic properties of the sample.

## SCXRD data and refinement

Table S1 summarizes the crystallographic information obtained from the refinement of synchrotron SCXRD of $MnTe_2$ at several temperatures.

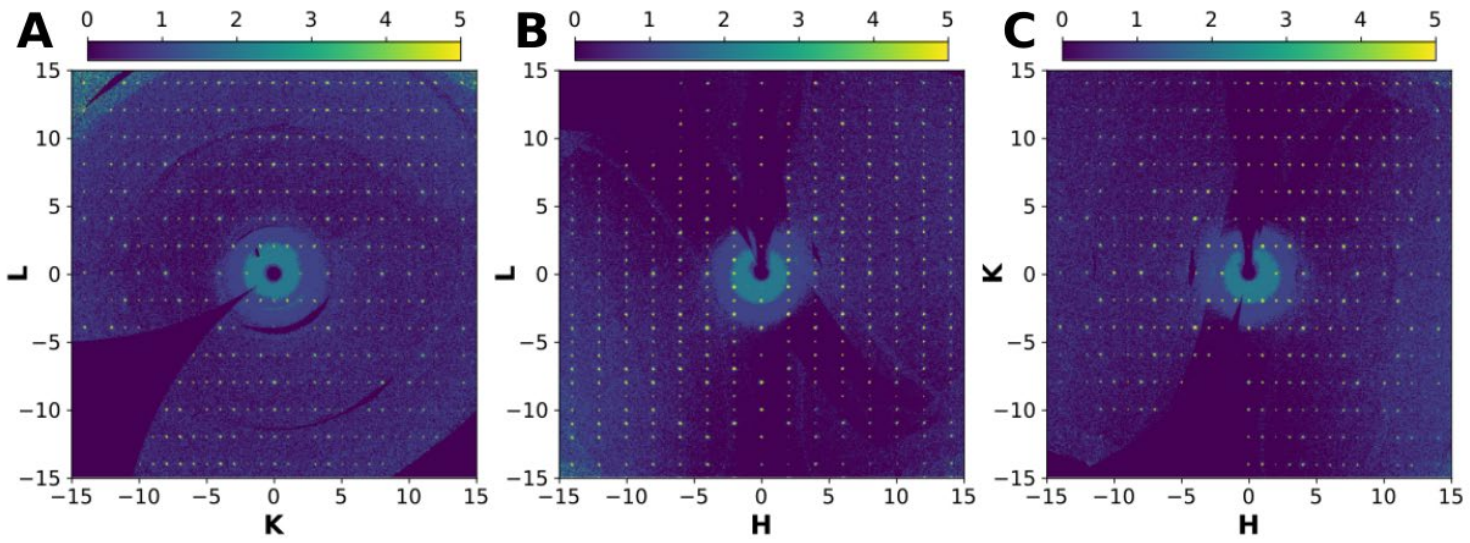

***Fig. S1. Synchrotron SCXRD precession images of $MnTe_2$ along (A) $[100]$, (B) $[010]$, and (C) $[001]$ directions.***

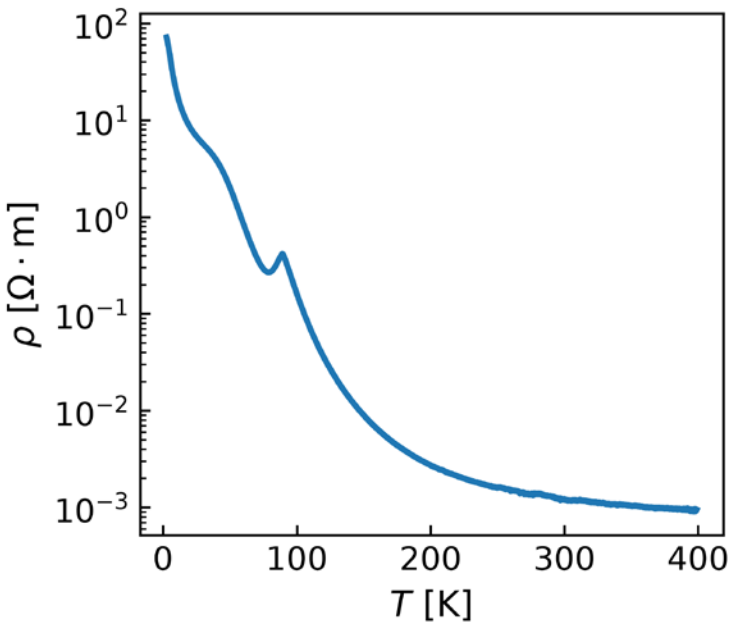

***Fig. S2. Temperature dependence of the resistivity of a $MnTe_2$ single crystal.*** *The AFM transition at $T_N \approx 90$ K and the anomaly at $T_{cant} \approx 14$ K are clearly shown.*

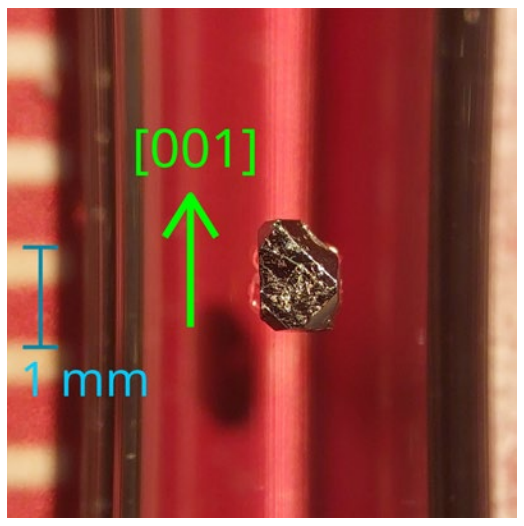

***Fig. S3. A $MnTe_2$ single crystal mounted on the quartz paddle for MPMS measurement.***

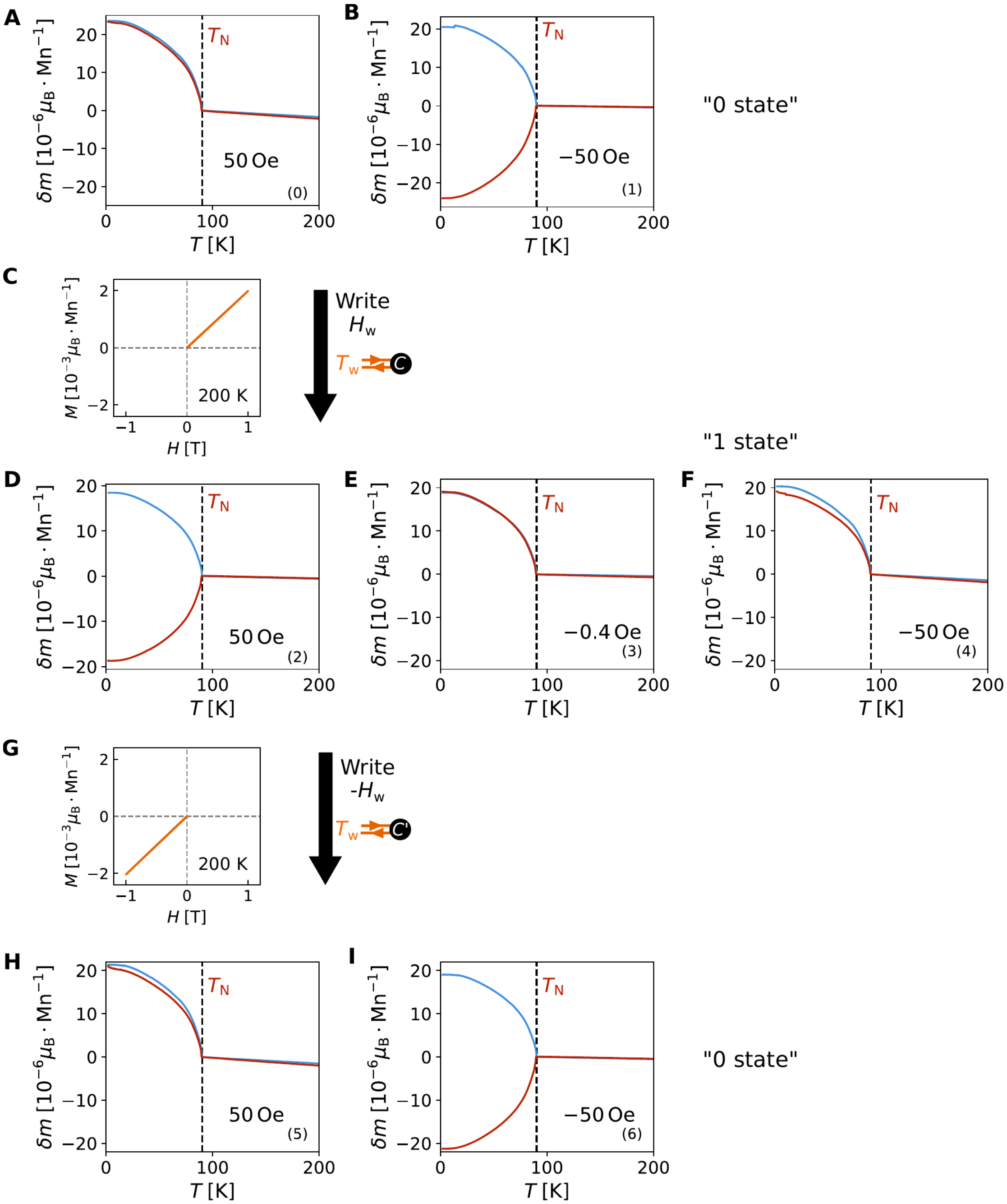

***Fig. S4. Bistable memory switching in $MnTe_2$ single crystal S2.*** *Red and blue lines show zfc-FW and FC measurements, respectively. The sign of magnetic field is given with respect to $[001]$-direction, thus positive and negative fields are parallel to $[001]$ and $[00\bar{1}]$, respectively. The numbers in the parentheses indicates the order of the thermal cycles. The FC-$\delta m$’s are always parallel to the applying magnetic fields, whereas the zfc-FW-$\delta m$’s are switchable between $[001]$ and $[00\bar{1}]$ orientations. Once written, the zfc-FW state remains nonvolatile between thermal cycles.*

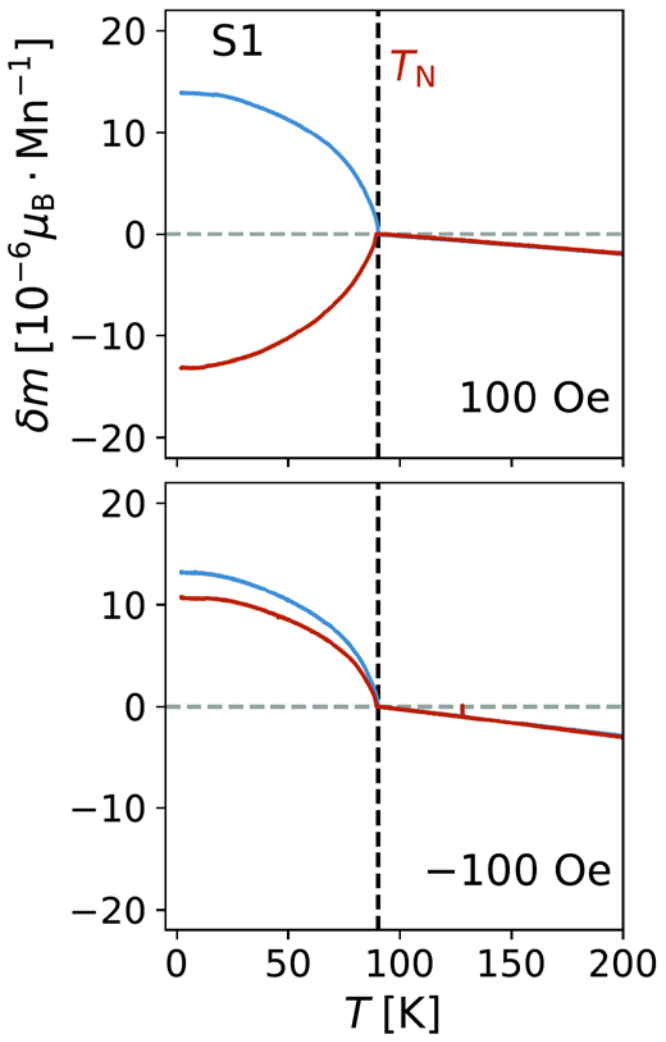

***Fig. S5. Robustness of $\delta m$ direction through thermo-magnetic cycles in crystal S1.*** *Red and blue lines show zfc-FW and FC measurements, respectively. The sign of magnetic field is given with respect to $[001]$-direction. Positive and negative fields are parallel to $[001]$ and $[00\bar{1}]$, respectively.*

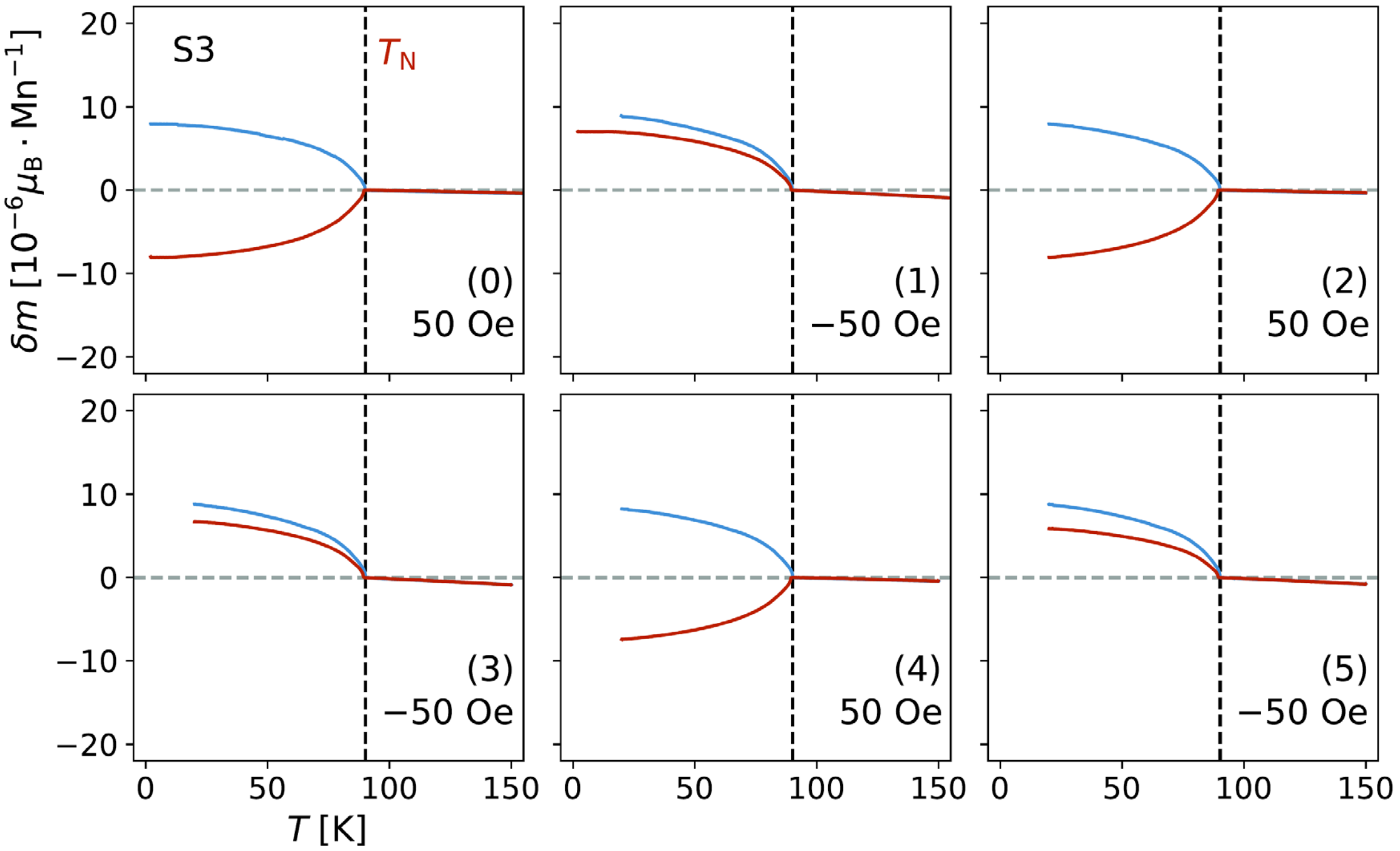

***Fig. S6. Robustness of $\delta m$ direction through 6 thermo-magnetic cycles in crystal S3.*** *Red and blue lines show zfc-FW and FC measurements, respectively. The sign of magnetic field is given*

*with respect to* $[001]$*-direction, thus positive and negative fields are parallel to* $[001]$ *and* $[00\bar{1}]$*, respectively. The numbers in the parentheses indicate the order of the thermal cycles. The FC-*$\delta m$*'s are always parallel to the applying magnetic fields, whereas the zfc-FW-*$\delta m$*'s are switchable between* $[001]$ *and* $[00\bar{1}]$ *orientations.*

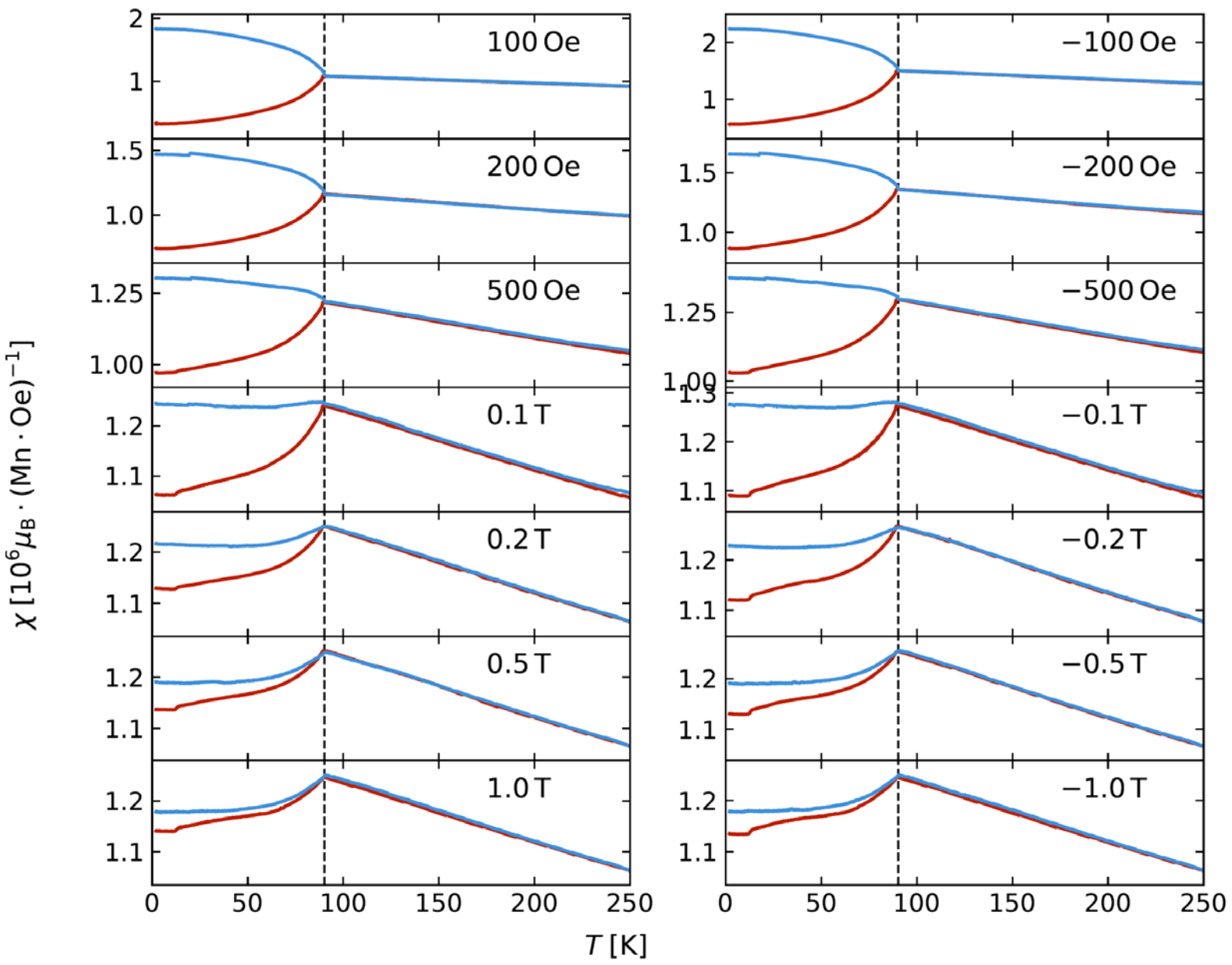

***Fig. S7. Temperature dependence of magnetic susceptibility at different magnetic fields.*** *Red lines: zfc-FW measurements, blue lines: FC measurements. The sign of magnetic field is with respect to* $[001]$*-direction, thus positive fields are parallel to* $[001]$ *and negative fields are along* $[00\bar{1}]$.

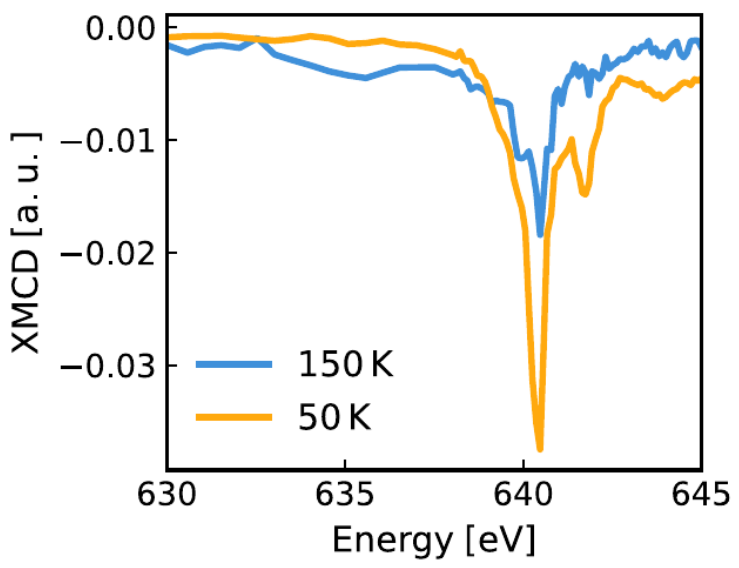

***Fig. S8. XMCD signal collected above and below*** $T_N$***.***

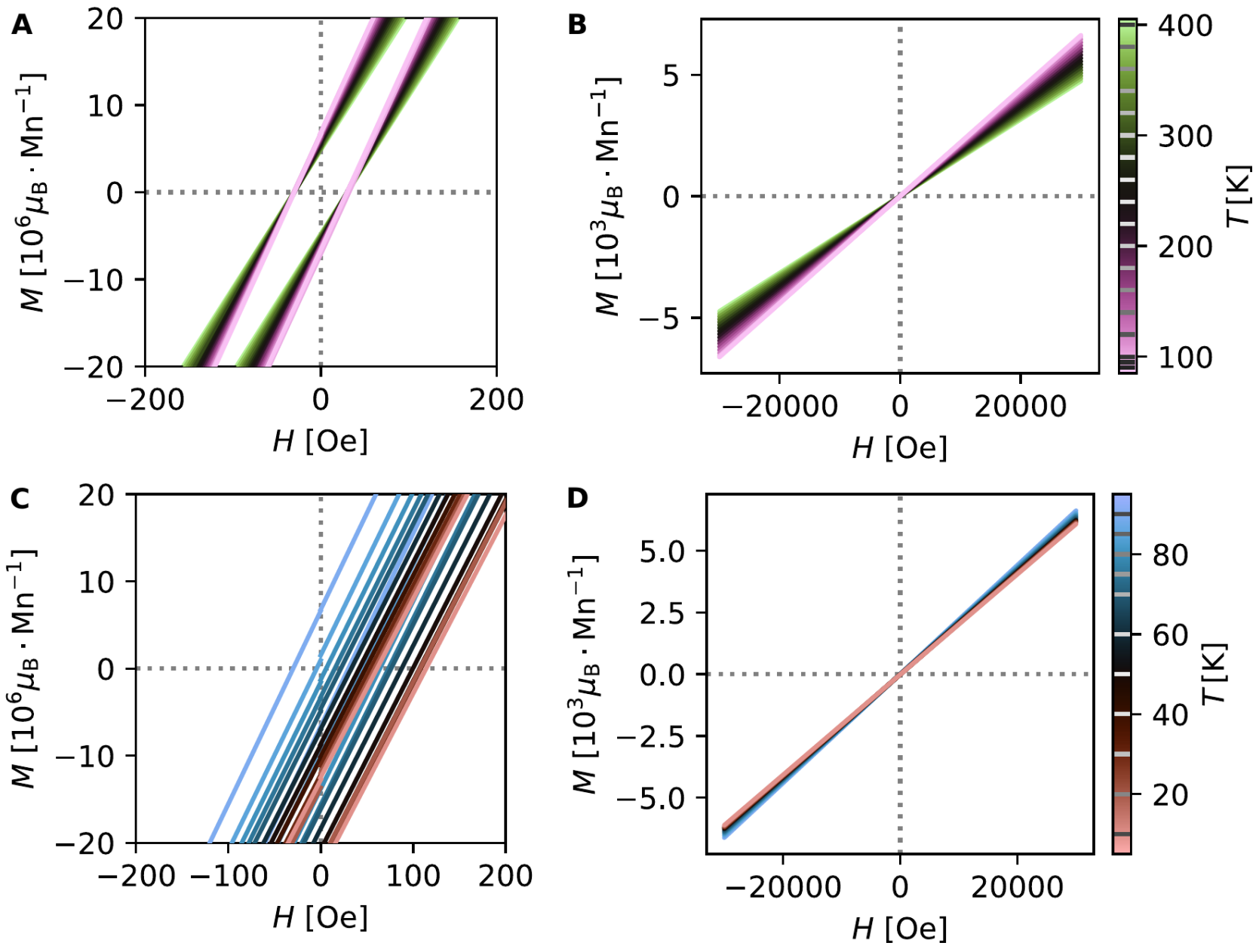

***Fig. S9. Magnetization curves measured at different temperatures.*** *(**A**, **B**) In SRMC phase at $T > T_N$, and (**C**, **D**) in AFM at $T < T_N$. (**A**) and (**C**) show that the low-field EB-displacements only appear in the AFM order. The temperatures are indicated by the colors.*

***Table S1. Crystallographic information obtained from refinement of synchrotron SCXRD.***

| **Temperature** | **40 K** | **60 K** | **70 K** | **100 K** |
| --- | --- | --- | --- | --- |
| Wavelength (Å) | 0.2479 | 0.2479 | 0.2479 | 0.2463 |
| $a = b = c$ (Å) | 6.9237(3) | 6.9246(3) | 6.9246(3) | 6.9336(2) |
| $\alpha = \beta = \gamma$ (°) | 90 | 90 | 90 | 90 |
| Volume ($Å^3$) | 331.91(4) | 332.04(4) | 332.04(4) | 333.33(3) |
| $\rho$, calculated (g $cm^{-3}$) | 6.207 | 6.204 | 6.204 | 6.180 |
| Abs. coeff. ($mm^{-1}$) | 6.032 | 6.030 | 6.004 | 5.863 |
| $F(000)$ | 516 | 516 | 516 | 516 |
| $\theta$ range (°) | 1.777–9.942 | 1.777–9.940 | 1.777–9.940 | 1.763–9.916 |
| Index ranges | $-9 \leq h, k, l \leq 9$ | $-9 \leq h, k, l \leq 9$ | $-9 \leq h, k, l \leq 9$ | $-9 \leq h, k, l \leq 9$ |
| Reflections collected | 13208 | 13148 | 13155 | 16119 |
| Independent reflections | 160<br>$R_{\text{int}} = 0.0509$ | 160<br>$R_{\text{int}} = 0.0521$ | 160<br>$R_{\text{int}} = 0.0530$ | 164<br>$R_{\text{int}} = 0.0530$ |
| Completeness to $q = 8.554$ $Å^{-1}$ | 100% | 100% | 100% | 100% |
| Data / restraints / parameters | 160 / 0 / 7 | 160 / 0 / 7 | 160 / 0 / 7 | 164 / 0 / 7 |
| Goodness-of-fit | 1.218 | 1.258 | 0.974 | 1.242 |
| $R$ indices $[I > 2\sigma(I)]$ | $R_{\text{obs}} = 0.0043$<br>$wR_{\text{obs}} = 0.0115$ | $R_{\text{obs}} = 0.0043$<br>$wR_{\text{obs}} = 0.0120$ | $R_{\text{obs}} = 0.0042$<br>$wR_{\text{obs}} = 0.0108$ | $R_{\text{obs}} = 0.0037$<br>$wR_{\text{obs}} = 0.0101$ |
| $R$ indices [all data] | $R_{\text{all}}$ | $R_{\text{all}}$ | $R_{\text{all}}$ | $R_{\text{all}}$ |

| **Temperature** | **40 K** | **60 K** | **70 K** | **100 K** |
| --- | --- | --- | --- | --- |
| | $wR_{\text{all}} = 0.0115$ | $wR_{\text{all}} = 0.0120$ | $wR_{\text{all}} = 0.0108$ | $wR_{\text{all}} = 0.0101$ |
| Extinction coefficient | 0.0103(16) | 0.0104(17) | 0.0106(15) | 0.0167(16) |
| Max. extinction ($hkl$) | 4.6% (102) | 4.6% (102) | 4.8% (102) | 7.4% (102) |
| $T_{\text{min}},\ T_{\text{max}}$ | 0.7605, 0.8811 | 0.7654, 0.8798 | 0.7546, 0.8759 | 0.7528, 0.8819 |
| Largest difference peak and hole (e $Å^{-3}$) | $0.254, -0.189$ | $0.223, -0.288$ | $0.251, -0.253$ | $0.259, -0.203$ |